%% file: manuscript.tex
\ifdefined\pdfinfoomitdate
\pdftrailerid{}
\fi
\documentclass{dtgspreprint}
\usepackage{cite,amsmath,amssymb,graphicx,textcomp,booktabs,multicol}
\usepackage[hidelinks,unicode]{hyperref}
\usepackage{etoolbox}
\makeatletter
\newcommand{\submissionfolio}{\def\@oddfoot{\hfill{\footerpagefont\thepage}}\def\@evenfoot{{\footerpagefont\thepage}\hfill}}
\apptocmd{\ps@headings}{\submissionfolio}{}{}
\apptocmd{\ps@titlepage}{\submissionfolio}{}{}
\patchcmd{\@maketitle}{Digital Object Identifier\space\@doi}{}{}{}
\patchcmd{\thebibliography}{\addcontentsline}{\phantomsection\addcontentsline}{}{}
\newcommand{\tablecaption}[1]{\def\@captype{table}\caption{#1}}
\newcommand{\figurecaption}[1]{\def\@captype{figure}\caption{#1}}
\makeatother
\newcommand{\orcidmark}[1]{\href{https://orcid.org/#1}{\raisebox{.12ex}{\includegraphics[height=1.6ex]{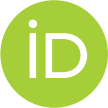}}}}
\newlength{\resultclearance}
\newcommand{\afterresultblock}[1][0pt]{\par\addvspace{\dimexpr\resultclearance+#1\relax}}
\hypersetup{pdftitle={DeltaTwin-GS for Rate-Constrained Updates to 3D Gaussian Digital Twins},pdfauthor={Jaroslav Venjarski, Gregor Rozinaj, Marek Vančo, Šimon Tibenský}}
\begin{document}
\pagestyle{headings}
% Keep natural heading and paragraph spacing above and around Algorithm 1.
\raggedbottom
\history{}\doi{}\vol{}\year{}
\title{DeltaTwin-GS for Rate-Constrained Updates to 3D Gaussian Digital Twins}

\author{JAROSLAV VENJARSKI\,\orcidmark{0000-0001-7944-4891}, GREGOR ROZINAJ\,\orcidmark{0000-0001-7554-4748}, MAREK VANČO\,\orcidmark{0000-0003-3929-0183}, AND ŠIMON TIBENSKÝ\,\orcidmark{0009-0002-2417-2811}}

\address{Institute of Multimedia Information and Communication Technologies, Faculty of Electrical Engineering and Information Technology, Slovak University of Technology in Bratislava, 812 19 Bratislava, Slovakia}

\corresp{Corresponding author: Jaroslav Venjarski (e-mail: jaroslav.venjarski@stuba.sk).}

\tfootnote{This work was supported in part by the Faculty of Electrical Engineering and Information Technology of the Slovak University of Technology in Bratislava under Contract FEI-VZ-PIT-2025-05. Additional support came from \textit{ESG AI Agent within an Orchestrated Multi-Agent AI Architecture for ESG Reporting} (Project 401101D024, Call PSK-MH-011-2024-DV-EFRR) and \textit{Research, Development, Testing and Validation of the Integration of AI-Driven 5G/6G with Edge Computing for Ultra-Low-Latency, Reliable and Secure Communication Systems with Potential Applications in Industry, Transport and Healthcare} (Project NFP401101C689, Call PSK-MSVVM-020-2024-DV-EFRR). The KEGA project \textit{Modern Educational Tools for Nanotechnology in Agriculture: A University Textbook and a Digital Platform} also supported this work (Project 031SPU-4/2026).}

\markboth{Venjarski \headeretal: DeltaTwin-GS for Rate-Constrained Updates}{Venjarski \headeretal: DeltaTwin-GS for Rate-Constrained Updates}

\begin{abstract}
A receiver that retains a 3D Gaussian scene can update it even when the complete change exceeds its byte budget. DeltaTwin-GS groups edits, deletions, and additions into chunks tied to the receiver's checkpoint. The encoder estimates the reduction in image error per encoded byte, penalizes damage to unchanged regions, and rescores groups as the packet grows. The receiver applies complete chunks without training images or optimization. At a cap of 25\% of the complete lossless update size, the selected prefix achieved higher full-image peak signal-to-noise ratio (PSNR) than the complete update on six synthetic transitions and the CL-Splats desk scene. On changed pixels, its PSNR was higher than a parameter-magnitude baseline on three of six synthetic transitions, including a 0.002 dB difference on L1 deletion. Differences ranged from \ensuremath{-}0.46 to +1.93 dB. The baseline led on five of six transitions at both the 5\% and 10\% caps. Across the seven benchmark cases, encoding the same selected edits with 8-bit residuals saved 68.2--71.6\% of bytes, with absolute full-image PSNR changes below 0.018 dB. On a separate physical object insertion requiring silhouette-assisted reconstruction, the baseline led by 0.021 dB in full-image PSNR. These measurements distinguish the scene-dependent benefit of selection from the consistent byte savings observed at fixed selection.
\end{abstract}


\titlepgskip=-14pt
\maketitle
\section{Introduction}

\PARstart{A}{} digital twin may remain on a receiver for many hours while its physical scene changes only locally. Moving one object can alter its appearance, expose the background, and cast a new shadow. In 3D Gaussian splatting (3DGS) \cite{ref1}, each of those effects can involve many primitives. Once a server has fitted a new scene, it still has to decide which changes can reach the receiver within the available bytes. The complete fitted update is a useful reference, but it can degrade a retained scene. A Gaussian edited to explain a few training pixels may also affect an unchanged surface in another view. A large parameter displacement may have little visible effect, while several small displacements may only be useful together. These observations motivate ranking groups by the image change they produce when applied to a known base. DeltaTwin-GS constructs one ordered sequence of executable edits. It binds that sequence to a specific checkpoint, measures its serialized size, and lets the receiver stop at any complete chunk. We study three questions. How much of a localized change is visible at a given cap? When does scoring groups in training images improve on a cheaper parameter-only ranking? How much does numerical precision matter when the selected edits are held fixed?

The contributions are as follows.

\begin{itemize}

\item A packet format binds updates, deletions, and births to a verified base. The receiver can apply any complete prefix within its budget, using exact or quantized attributes.

\item A server-side rule estimates image improvement per encoded byte, accounts for damage to unchanged regions, and rescores groups against the current prefix.

\item Fixed-endpoint controls test group ordering against random permutations and isolate the byte cost of attribute precision. A physical insertion exposes differences in object coverage that full-image scores largely conceal.

\end{itemize}

\section{Related Work}

\subsection{Updating A Persistent Gaussian Scene}

3DGS represents a scene with explicit anisotropic primitives \cite{ref1}. Scaffold-GS organizes primitives around structured anchors \cite{ref2}, and 3DGStream updates Gaussians for successive video frames \cite{ref3}. CL-Splats detects changes across visits, lifts them into the scene, and restricts optimization to affected primitives. It also stores a history of local edits \cite{ref4}. We use its local optimizer on the benchmark scenes. Retaining local changes therefore precedes the delivery problem studied here.

GaussianUpdate adapts a Gaussian model to changes in the environment \cite{ref5}. GauUpdate studies object insertion under consistent global illumination \cite{ref6}. Cross-temporal splatting, GaME, adaptive 3DGS-SLAM, and Continual Gaussian Splatting address scene evolution under different observation and mapping assumptions \cite{ref7,ref8,ref9,ref10}. Their reconstructed states could motivate other endpoint producers. Our evaluation measures the delivery of specific fitted endpoints.

\subsection{Compression And Progressive Delivery}

Compressed 3DGS, LightGaussian, RDO-Gaussian, CSGaussian, and ELMGS reduce the cost of storing or rendering a Gaussian representation \cite{ref11,ref12,ref13,ref14,ref15}. PRoGS, LOD-GS, PCGS, and ProGS make a scene available at multiple levels of detail or quality \cite{ref16,ref17,ref18,ref19}. For dynamic video, 4DGC exploits temporal redundancy \cite{ref20}, and QUEEN learns sparse, quantized residuals between successive Gaussian states \cite{ref21}. Residual transmission and progressive refinement are established techniques.

Three systems are particularly close to the deployment setting. ReScene uses compositing weights to attribute image disagreement to Gaussians during reconstruction, then stores immutable updates to recover earlier visits \cite{ref22}. Siekkinen et al. stream spatial tiles of a persistent proxy obtained from game-engine buffers \cite{ref23}. SplatStream orders Gaussian data for fine-grained delivery using a volume--opacity importance measure \cite{ref24}. DeltaTwin-GS starts from an already fitted pair of states. It holds both states fixed, scores candidate edits on changed and unchanged training pixels per encoded byte, and revisits each estimate as other groups enter the prefix. This distinction defines a testable selection rule. A quantitative advantage over these systems would require a comparison on compatible inputs. 

\section{Problem Formulation}

Let \(M_0\) be the deployed base and \(M_1\) the locally optimized scene after a revisit. Each Gaussian stores its mean, log-scale, quaternion, opacity logit, and spherical-harmonic coefficients. A matched update modifies an existing row, a deletion removes one, and a birth appends a row. A packet contains a header H and ordered chunks \(C_1\), \ldots{}, \(C_K\). Let \(b_0\) be the length of H, and let \(b_j\) be the file offset immediately after chunk j. For a budget B \ensuremath{\geq} \(b_0\), the receiver takes the prefix ending at

\begin{equation}k(B)=\max\{j\in\{0,\ldots,K\}:b_j\le B\}.\label{eq:prefix}\end{equation}

A smaller budget carries no packet. A header alone leaves the base unchanged. The accounting includes the header and chunk framing. The cap excludes transport overhead and the previously deployed base.

Let \(E_c\) and \(E_u\) denote pooled RGB mean squared errors over changed training pixels and their complement, respectively. For region r, let S be the set of admitted operations. The error reduction from adding the operations in group g is

\begin{equation}D_r(g\mid S)=E_r(M_S)-E_r(M_{S\cup g}).\label{eq:reduction}\end{equation}

R(g) is the compressed chunk length including framing. The score rewards reductions in changed-region error and charges a penalty when unchanged-region error increases.

\begin{equation}u(g\mid S)=\big[D_c-\lambda_u\max(0,-D_u)\big]/R(g).\label{eq:score}\end{equation}

Both reductions in (3) refer to the same g and S. The singleton score uses the base, \(S=\varnothing\). This is a greedy estimate of gain per byte. Occlusion, compositing, and finite chunks make the value of a group depend on earlier choices.

\subsection{Interpreting Bytes And Latency}

A byte cap specifies which states the receiver can construct. For a single receiver waiting for a newly encoded prefix, a simple latency estimate is the sum of server time, transmission time, and client application time. A file of N bytes traversing a constant-rate link of r bits/s contributes 8N/r seconds. This serial model excludes capture, endpoint fitting, queueing, and protocol overhead. The calculation below uses measured bytes and processing times. Link throughput was not measured.

For the insertion in Table~\ref{tab:12}, v2 saves 1,018 bytes versus Magnitude, but adds 12.161 s of encoding and 17.361 ms of client time. Equal total latency under this model requires a link rate of only about 0.67 kbit/s. When the packet has already been encoded, the server term drops out of the client's waiting time.

\subsection{Receiver Invariants}

The decoder verifies the base before interpreting addresses. XOR32 recovers each selected matched attribute exactly and the receiver appends decoded births in the transmitted order. Surviving base rows outside the selected updates retain their original bits. These properties can be checked without rendering. Image quality is evaluated separately because exact application can reproduce a locally fitted edit that harms a held-out view.

\begin{figure*}[!t]\centering\includegraphics[width=.94\textwidth]{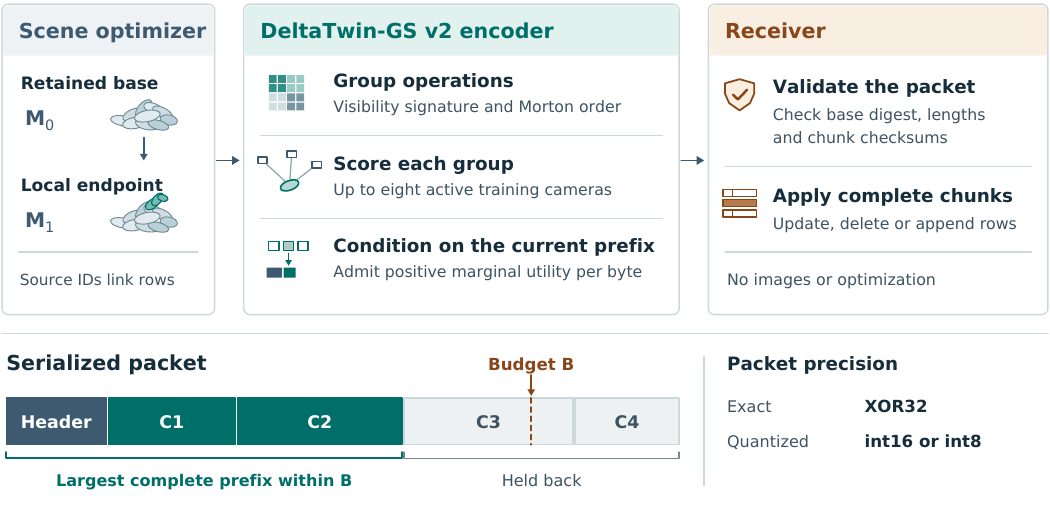}\caption{From an optimized endpoint to a byte-limited receiver. When the budget ends inside chunk \(C_3\), the client can apply the first two chunks. Scoring uses training observations at the server.}\label{fig:1}\end{figure*}

\section{DeltaTwin-GS Encoders}

\subsection{Row Identity And Coding Precision}

The v2 assembler carries each base row's source identifier through optimization. A surviving matched row retains its identifier. Duplicates and split children receive birth records, and any removed parent receives an explicit deletion. The legacy v1 assembler obtained correspondence by geometric matching and assignment. Its historical endpoints contained no births. The v1 selection rule can be evaluated separately on an explicit table of births.

For a matched float32 attribute, XOR32 stores the exclusive OR of the base and endpoint bit patterns. Repeating the operation with the verified base reconstructs the transmitted attribute exactly. A deletion carries its source identifier and a birth carries its attributes. The decoder appends births in chunk order and leaves unselected surviving rows untouched.

Both precision modes identify the base by its SHA-256 digest and record chunk order. XOR32 records the attribute layout. The quantized decoder reads shapes from the verified base. Each chunk has length fields and a CRC32 checksum. Base mismatch, malformed lengths, corrupt payloads, and conflicting row operations cause rejection. Compression uses zlib/DEFLATE \cite{ref25}, \cite{ref26}.

\subsection{Quantized Residuals}

Each attribute component has a separate scale within each group. Let a be the largest absolute residual of that component and q the bit depth (8 or 16). The scale and the reconstructed value are

\begin{equation}\begin{aligned}s&=a/(2^{q-1}-1),\\\hat{x}_1&=x_0+s\,\mathrm{round}((x_1-x_0)/s).\end{aligned}\label{eq:quant}\end{equation}

An all-zero component uses unit scale and a zero code. For births, the componentwise median is the origin. Origins, scales, identifiers, and framing all count toward the encoded length. Re-encoding one fixed prefix isolates the rate--distortion effect of numerical precision \cite{ref27}.

\subsection{Group Construction And Camera Support}

Each update or birth is represented by its endpoint mean. A deletion uses its base mean. Projection into the training images assigns each operation to the camera in which its projected point is nearest the image center. Within each signature, operations follow Morton order, and the resulting sequence is divided into G balanced groups.

In each camera, a representative point in front of the camera and inside the image contributes 1/max(z, 0.1)\textsuperscript{2} to its group's weight, where z is camera-space depth. A group uses at most eight views above 5\% of its maximum weight. Camera order resolves ties. If all weights vanish, scoring uses the first two available views. The weights use projected centers and omit occlusion. A candidate is scored against cached predictions for its active views. Each prediction reflects the last update scored in that view and can therefore lag the current prefix.

\subsection{Prefix Construction}

The server keeps the base, training images, masks, and predictions on the GPU. It evaluates a candidate by replacing its affected attributes, rendering the active cameras, and restoring the attributes. It masks deletions with zero opacity during scoring and reserves storage for births. The client removes deleted rows when it applies a packet. 

\begin{figure}[!htb]\raggedright\hrule\smallskip\footnotesize\textbf{Algorithm 1.  Visibility-conditioned prefix construction}\par Input: base \(M_0\), endpoint \(M_1\), source identifiers, training images, cameras, masks, group count G, and penalty \(\lambda_u\).\begin{enumerate}\setlength{\itemsep}{1pt}\setlength{\parskip}{0pt}

\item Form matched updates, deletions, and births. Partition by visibility signature and Morton order.

\item Encode each group to measure R(g) and cache the base predictions.

\item Evaluate singleton utility in active views, normalizing regional error sums by pixel counts over all training views.

\item Rank groups by (3), using the group identifier to break ties.

\item For each of the first 16 admissions, reevaluate up to three leading candidates and admit the one with the highest positive score. Then proceed one candidate at a time in the remaining singleton order. If the best candidate scores zero or less, discard it and reconsider the queue. After each admission, refresh predictions only for the views evaluated for that group.

\item Serialize the admitted sequence. Return the longest complete prefix satisfying (1) at the requested cap.

\end{enumerate}\smallskip\hrule\end{figure}

\begingroup\interlinepenalty=10000 The resulting order is shared across budgets. A 100\% cap equals the size of the complete one-group reference delta. A multi-chunk encoder may exhaust its positive candidates or use extra framing before it can transmit every edit. Progressively adding a decodable chunk can also lower quality on a held-out view.\par\endgroup

\newpage
\section{Experimental Setup}

\subsection{Data, Partitions, And Endpoint Fitting}

We use the public images and base checkpoints from the \href{https://huggingface.co/datasets/ackermannj/cl-splats-dataset}{CL-Splats dataset} \cite{ref4}. The six synthetic transitions comprise Level 1 (L1) addition, deletion, movement, and multiple changes, L2 movement, and L3 deletion. Each has 50 training views and 25 test views. The real desk scene from the same dataset has 29 changed-state optimization views and nine test views, obtained by holding out every fourth image in filename order. Its released base is used directly. We also recorded an office mug insertion (Section VI-G). The original office videos are private.

The benchmark endpoints use 500 CL-Splats steps and spherical-harmonic degree three. On L1 add, L1 multi, and desk, the densification window starts at 100 and ends at 450, with interval 100 and a gradient threshold of 2 \ensuremath{\times} \(10^{-4}\). The strict lower bound makes steps 200, 300, and 400 eligible, counting from zero. The other synthetic transitions use no densification. The original 500-step producer starts densification at 500 and executes no growth callback. For desk, 23 of 29 training views pass monocular-depth alignment for change lifting. All 29 enter photometric optimization.

\newpage

The new synthetic endpoints use principal points (W/2, H/2) with half-integer rasterizer samples in fitting, scoring, and evaluation. Historical v1 endpoints use their native training convention and form a separate comparison. Desk retains the undistorted pinhole calibration supplied with the dataset. Images are 480 \ensuremath{\times} 270 for benchmark evaluation, with intrinsics scaled accordingly. Synthetic scenes use a white background and physical scenes use black.

\subsection{Comparators And Outcomes}

No update retains \(M_0\). Complete local applies every endpoint operation. Magnitude ranks matched displacements after robust component normalization, ranks deletions by opacity magnitude, and assigns births the median matched-update magnitude. With no matched updates, all births have priority one. It partitions the resulting stable order into balanced groups. Magnitude therefore changes both group membership and order relative to v2. Full-view singleton ranks the same spatial groups as v2 by their utility at the base on all training views. V1 keeps this fixed order, including nonpositive groups. A visibility-limited singleton control isolates camera selection from conditioning.

V2 uses G = 64, \(\lambda_u\) = 2, and XOR32. We evaluate 1\%, 5\%, 10\%, 25\%, 50\%, 75\%, and 100\% of each complete one-group XOR32 update. Each selector receives the same cap and endpoint within a comparison. The actual file lengths may differ because only complete chunks fit.

Multi-view change localization estimates cross-time differences \cite{ref28}. Training masks use the CL-Splats detector with DINOv2 features \cite{ref29} and the released depth component \cite{ref30}. For synthetic test images at matched poses, we threshold maximum absolute RGB-channel change at 3/255 and dilate once with a 7 \ensuremath{\times} 7 square. We average regional peak signal-to-noise ratio (PSNR) over views containing the relevant region. Full-image PSNR, structural similarity (SSIM, 11 \ensuremath{\times} 11 uniform window) \cite{ref31}, and learned perceptual image patch similarity (LPIPS, AlexNet with normalized RGB inputs) \cite{ref32} use all test views. Test images and test masks are excluded from packet scoring.

\onecolumn\flushbottom

\section{Experimental Results And Ablations}

\par\addvspace{5pt}\noindent\input{tables/table1.tex}\afterresultblock[-5.4pt]

\noindent\input{tables/table2.tex}\afterresultblock[1pt]

\begin{multicols}{2}
\subsection{Quality At A Quarter Of The Complete Update Size}

Across the six synthetic transitions, v2 improves changed-region PSNR over the base by 0.091--4.693 dB. Against Magnitude, the largest gain occurs on L1 add (+1.927 dB) and the largest loss on L3 delete (about \ensuremath{-}0.46 dB). On L1 delete, changed-region scores differ by only 0.002 dB, but v2 preserves 0.868 dB more unchanged-region PSNR. The region that determines the ranking therefore matters.

Across all seven endpoints in Table~\ref{tab:1}, the v2 prefix uses 23.7--24.8\% of the complete file and exceeds its full-image PSNR by 0.070--2.321 dB. The complete update itself fell below the unmodified base on four of the seven endpoints. At the same cap, v2 exceeded Magnitude in full-image PSNR on five of seven endpoints and exceeded the base on six of seven. The complete update remains the reference for exact endpoint reconstruction. Higher image PSNR does not imply a more accurate 3D surface.
\end{multicols}

\clearpage

\par\addvspace{4pt}\noindent\begin{minipage}{\linewidth}\centering
\includegraphics[width=0.97\linewidth]{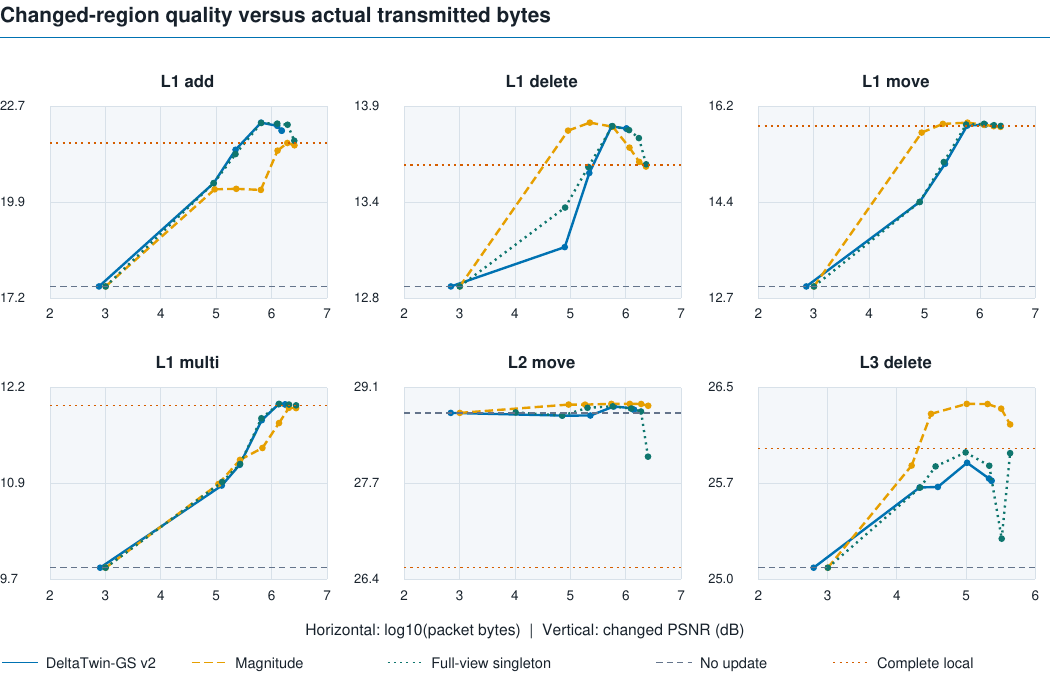}
\figurecaption{Held-out changed-region PSNR against the logarithm of actual transmitted bytes. Each series comprises seven nominal caps. The base and complete endpoint are horizontal references. Duplicate coordinates occur when two caps admit the same prefix.}
\label{fig:2}\end{minipage}\afterresultblock[-6pt]

\noindent\input{tables/table3.tex}\afterresultblock[3pt]

\begin{multicols}{2}
\subsection{Dependence On The Byte Budget}

At both 5\% and 10\%, Magnitude leads on five of six transitions (Table~\ref{tab:3}). L1 add is the exception at both caps. Variable chunk lengths give different packet sizes at the same cap. On L1 move, v2 trails by approximately 1.28 dB at 5\% and the difference falls below 0.01 dB at 50\%. Magnitude retains its lead on L2 move and L3 delete at every sampled cap above 1\%. Identical scores at 1\% reflect the base quality seen in Fig.~\ref{fig:2}.

At 25\%, the mean v2 advantage in changed-region PSNR was +0.290 dB across the six transitions. The median was \ensuremath{-}0.018 dB. Each transition has equal weight. On L1 add, v2 led in 23 of 25 paired views. On L3 delete, only six test views contained changed pixels. These within-transition counts describe the sampled views, which share a scene and endpoint.

\subsection{Cost Of Scoring And Conditioning}

Restricting singleton scoring to active views gives a 3.59--6.55-fold speedup over the all-view control (Table~\ref{tab:2}). The complete v2 encoder takes 3.38--12.66 s, or 14.6--33.8 times the corresponding Magnitude wall time. Conditioning alone takes 1.93--6.95 s. At 25\%, it changes PSNR by \ensuremath{-}0.005 to +0.104 dB relative to the visibility-limited singleton rule, using changed-region PSNR on synthetic transitions and full-image PSNR on desk. Only one v2 curve is nondecreasing across the sampled caps under these metrics.

Client times cover reading, decoding, and applying the packet. Server timings exclude local endpoint fitting and network delivery. Repeated encoder runs reproduced the evaluated files on this workstation.
\end{multicols}

\clearpage

\par\addvspace{4pt}\noindent\begin{minipage}{\linewidth}\centering
\includegraphics[width=0.84\linewidth]{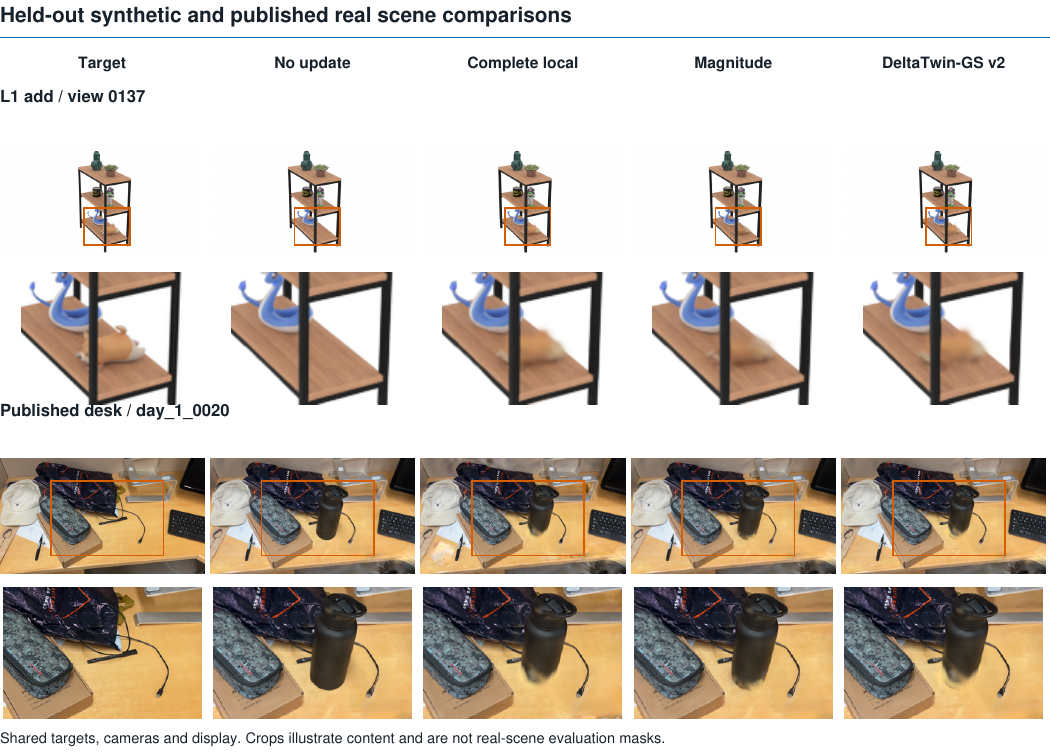}
\figurecaption{Fixed held-out synthetic and desk views. Each enlarged crop uses the same position for all methods. In the desk example, residual bottle geometry is visible after the full local update and after packet application. The desk crop is illustrative.}
\label{fig:3}\end{minipage}\afterresultblock[-6pt]

\noindent\input{tables/table4.tex}\afterresultblock[-5.4pt]

\noindent\input{tables/table5.tex}\afterresultblock[-2pt]

\begin{multicols}{2}
\subsection{Preserving The Base While Changing The Scene}

Desk provides a physical example of the difference between global fidelity and successful object removal. V2 reaches 19.514 dB on nine held-out images, ahead of the base (18.437), Magnitude (18.996), and the complete update (19.365). SSIM is 0.8269 and LPIPS is 0.1615. The top of the removed bottle is still visible in the reconstructed scene (Fig.~\ref{fig:3}). Without a regional reference mask, the full-image scores cannot establish successful removal.

In the illustrated desk crop, the complete update scores 16.81 dB and v2 scores 16.73 dB (Table~\ref{tab:5}), reversing their full-image ranking averaged across desk views. Crop PSNR uses all RGB samples in the rectangle, with peak 255. We measured these crops after selecting the views for illustration. Each rectangle includes background pixels, so its score describes the displayed image patch.
\end{multicols}

\clearpage

\par\addvspace{4pt}\noindent\begin{minipage}{\linewidth}\centering
\includegraphics[width=0.94\linewidth]{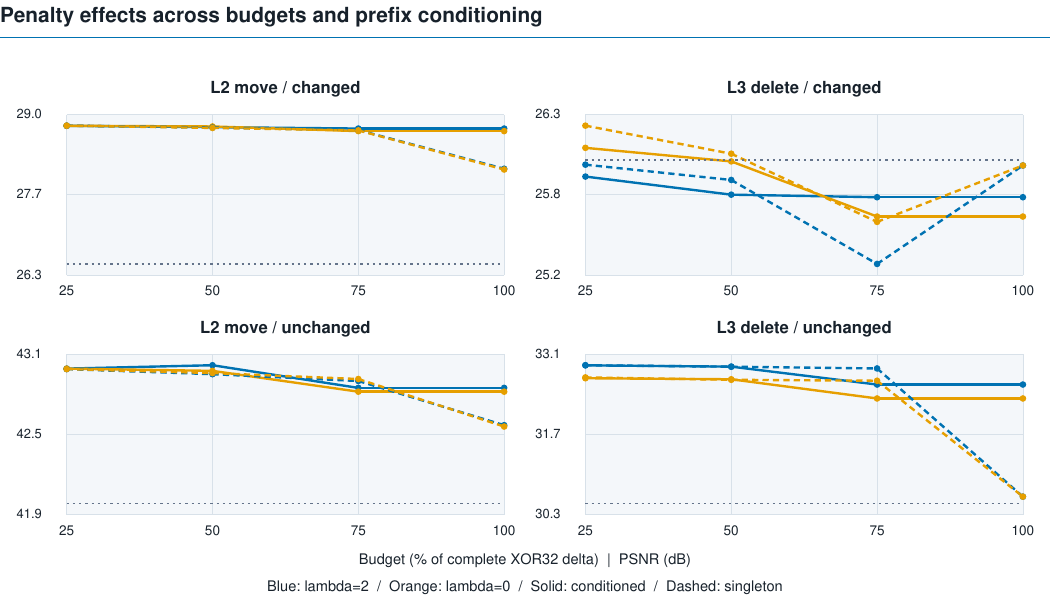}
\figurecaption{Effect of penalizing increases in unchanged-region error across four byte caps. Solid curves use cumulative conditioning and dashed curves use full-view singleton ordering. The dotted gray line gives the complete endpoint.}
\label{fig:4}\end{minipage}\afterresultblock[-5.6pt]

\noindent\input{tables/table6.tex}\afterresultblock[-1pt]

\begin{multicols}{2}
At 25\%, four of six singleton selections are identical with and without the penalty. The largest conditioned trade-off occurs on L3 delete, where unchanged-region PSNR improves by 0.225 dB while changed-region PSNR falls by 0.194 dB. On this transition at 75\% and 100\%, both regional scores improve. The penalty acts on training error. Its held-out effect depends on which groups fit together.
\end{multicols}

\clearpage

\par\addvspace{4pt}\noindent\begin{minipage}{\linewidth}\centering
\includegraphics[width=0.95\linewidth]{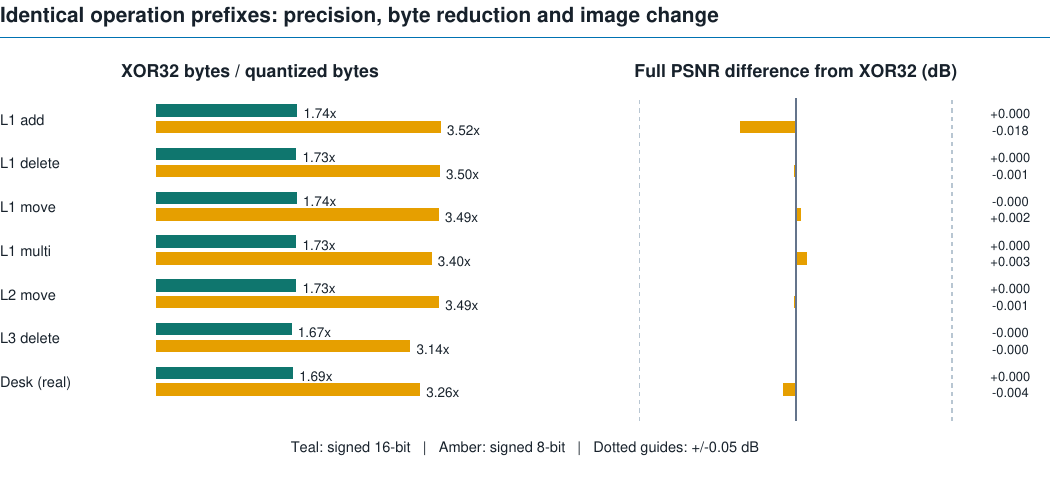}
\figurecaption{File size and change in full-image PSNR when the same v2 operations are encoded with 16-bit or 8-bit residuals. The \ensuremath{\pm}0.05 dB lines are visual guides.}
\label{fig:5}\end{minipage}\afterresultblock[-6pt]

\noindent\input{tables/table7.tex}\afterresultblock[-5.4pt]

\noindent\input{tables/table8.tex}\afterresultblock[4pt]

\begin{multicols}{2}

\subsection{Precision And Group Size}

The 8-bit files are 68.2--71.6\% smaller than XOR32 for the same selected operations. Full-image PSNR changes by \ensuremath{-}0.0178 to +0.0035 dB. The largest changed-region loss is 0.0201 dB on L1 add (Table~\ref{tab:7}). At 16 bits, the largest absolute full-image difference rounds to 0.0001 dB. These are matched-operation comparisons. An equal-byte evaluation that spends the saved bytes on additional groups would answer a different question.

Doubling G from 64 to 128 improves L1 add by 0.239 dB in the changed region and costs another 6.52 s of server work. On L1 multi, the same change costs 6.27 s and lowers the score by 0.043 dB (Table~\ref{tab:8}). Finer groups can improve allocation but increase the number of render evaluations.
\end{multicols}

\clearpage

\par\addvspace{5pt}\noindent\input{tables/table9.tex}\afterresultblock[-5pt]

\noindent\input{tables/table10.tex}\afterresultblock[-2pt]

\begin{multicols}{2}
\subsection{Ordering And Endpoint Variability}

V2 exceeds the best of five random permutations on each synthetic transition. Its margin over the best random order ranges from 0.075 dB on L2 move to 1.671 dB on L1 move. Ordering thus matters even where Magnitude beats v2. These five controls do not establish an optimum or a significance level. Across three optimization seeds, the standard deviation of v2 changed-region PSNR is 0.010--0.203 dB on the three tested transitions (Table~\ref{tab:10}). The paired differences retain the same sign across all three seeds within each transition. V2 leads on L1 add and L1 multi, and Magnitude leads on L2 move.

\subsection{A Physical Object Insertion}

We recorded an office table before and after inserting a green mug. At each state, one smartphone video provides reconstruction images and a separate video provides evaluation images. COLMAP \cite{ref33} registered all 58 base and 64 changed-state training cameras. Median native sparse-point reprojection errors were 0.478 and 0.622 pixels, respectively. We undistorted 1920 \ensuremath{\times} 1080 frames to 960 \ensuremath{\times} 540 and localized evaluation cameras against fixed training points, without evaluation bundle adjustment or triangulation. Near-pose exclusions left 40 base and 31 changed-state evaluation views. These views were fixed before inspection of Gaussian renders. The camera path has limited height variation.

The base was trained for 30,000 steps on base reconstruction images alone. Held-out mean and median PSNR were 24.997 and 26.177 dB, with SSIM 0.8938 and LPIPS 0.1622. The median exceeded the 20 dB threshold. Visual inspection found 32 of 40 views structurally usable, exactly the predefined floor. All eight views with severe haze or floaters remained in the evaluation.

The original 500-step local fit produced a diffuse patch with no coherent silhouette, rim, or handle (Fig.~\ref{fig:6}). Two cached controls shared initialization, masks, random streams, and optimizer schedule and varied growth activation. Enabling growth produced 2,492 new rows and still failed to reconstruct the object. Compared with the cached no-growth control, growth increased full-image training PSNR by 0.120 dB and reduced crop PSNR by 0.150 dB (Table~\ref{tab:11}). These endpoints did not proceed to delivery evaluation.
\end{multicols}

\par\addvspace{5pt}\noindent\input{tables/table11.tex}\afterresultblock

\clearpage

\par\addvspace{4pt}\noindent\begin{minipage}{\linewidth}\centering
\includegraphics[width=0.79\linewidth]{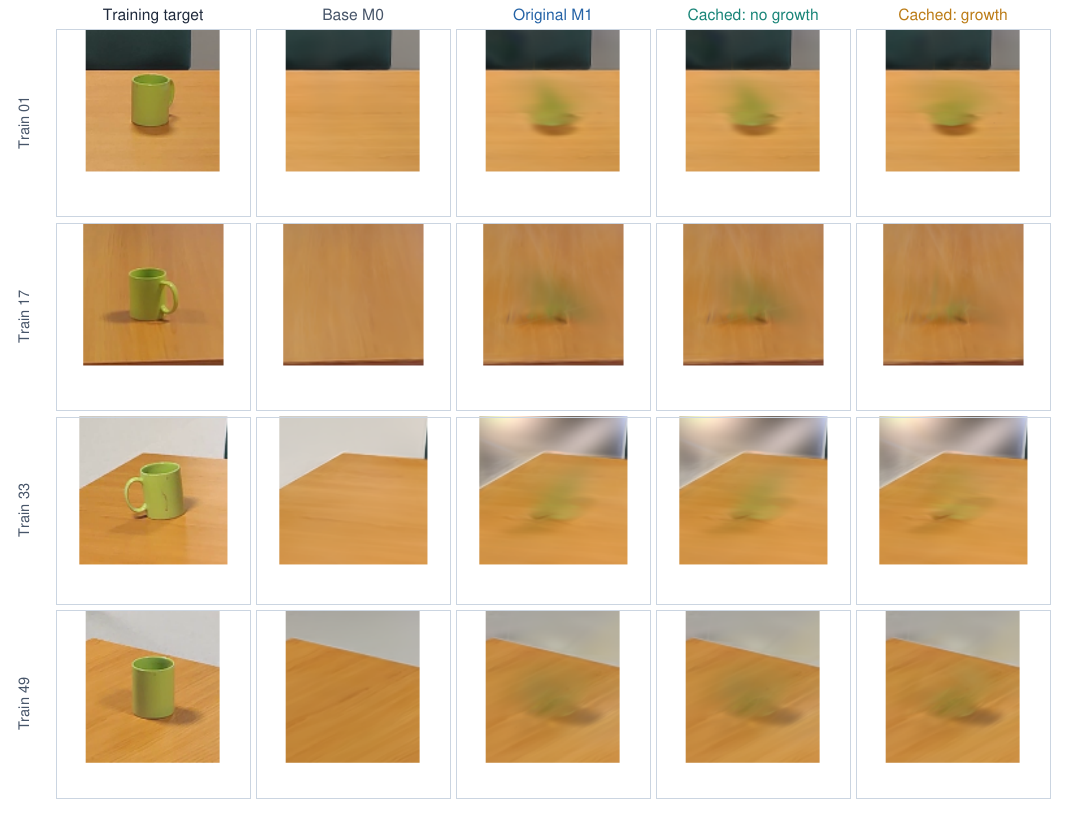}
\figurecaption{Four reconstruction views from the changed-state video (0001, 0017, 0033, and 0049). Within each row, all states use the same crop. The automatic fits remain diffuse even when densification creates new Gaussians.}
\label{fig:6}\end{minipage}\afterresultblock[-4.3pt]

\noindent\input{tables/table12.tex}\afterresultblock[-1.5pt]

\begin{multicols}{2}

\subsection{Decoupling Reconstruction From Delivery}

The training detector covered 99.78\% of the object silhouette and 34.11\% of the entire image. Only 29 of 15,601 activated centers and 12 of 2,492 new rows fell within one voxel of the subsequently recovered object volume. These retrospective counts indicate weak spatial support at the insertion. They cannot identify a single cause among depth lifting, optimization, and base artifacts.

A scene-assisted fit used color silhouettes from 56 changed-state reconstruction views to form a relaxed visual hull \cite{ref34}. Surface samples initialized 3,058 new Gaussians, optimized for 1,400 steps. All 647,144 base rows remained bit-identical. On eight reserved reconstruction-video views, median silhouette intersection over union was 0.847, and the rim and handle were visible. These eight views assess the fit within the reconstruction video. The 31 delivery-evaluation views come from another recording.

Each selector received the same 3,058 births, 64 training views, detector masks, and native principal-point convention. The full-view v1 rule scored the explicit birth table. V2 used its default grouping and settings. Magnitude assigned equal priority to every row, so stable input order determined its groups. Scoring used 480 \ensuremath{\times} 270 images and evaluation used 960 \ensuremath{\times} 540 images after locking each packet.

At the common cap, all three selectors sent 15 chunks and 717 or 718 births. Magnitude led v2 by 0.021 dB in full-image PSNR and 2.043 dB on the annotated object core (Table~\ref{tab:12}). The regional scores use target-derived object and shadow annotations with an excluded boundary band. The core includes the visible rim and handle. The 31 AI-assisted annotations have no independent human validation, so we treat these regional comparisons as exploratory. On the rectangular E0019 crop, Magnitude also leads (20.63 versus 20.30 dB, Table~\ref{tab:5}). This single-view check uses no object mask. Full-image scores use the unmasked targets.
\end{multicols}

\clearpage

\par\addvspace{4pt}\noindent\begin{minipage}{\linewidth}\centering
\includegraphics[width=0.85\linewidth]{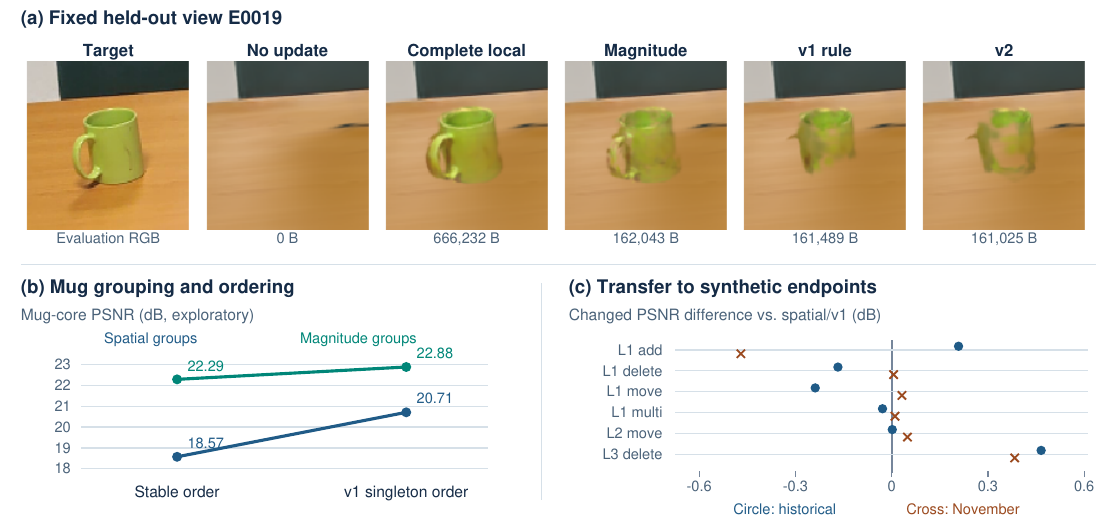}
\figurecaption{Physical insertion and grouping controls. (a) Held-out view E0019 with the same crop across states. (b) Group membership crossed with ordering on a fixed recovered endpoint. (c) The change from spatial groups to Magnitude-derived groups at fixed v1 ordering. Crosses and dots denote different endpoints of the same six synthetic transitions.}
\label{fig:7}\end{minipage}\afterresultblock[2.3pt]

\begin{multicols}{2}

\subsection{What Changes When Groups Are Rearranged?}

After observing the insertion result, we crossed two groupings with two orders (Fig.~\ref{fig:7}). With stable order, replacing spatial groups with Magnitude-derived groups raised core PSNR from 18.573 to 22.291 dB (+3.718). With v1 singleton ordering fixed, the same replacement raised it from 20.708 to 22.884 dB (+2.176), and two-voxel center coverage rose from 40.9\% to 91.0\%. The recovered volume provides the reference for this coverage diagnostic. All 32 birth-priority tie shuffles and the reverse-order control exceeded the original v1 prefix. The 101 tested prefixes include those controls and separate random group orders.

This post hoc grouping effect transferred unevenly. With v1 ordering, Magnitude-derived membership led spatial membership on three of six historical synthetic endpoints (mean difference +0.040 dB) and five of six newer endpoints (+0.002 dB), including a 0.470 dB loss on the newer L1 add. Both cohorts use the same six transitions. On desk, full-image PSNR rose from 19.516 to 19.601 dB under a common 272,096-byte cap. Uniform mixing generally lowered synthetic quality.

\section{Discussion And Limitations}

Image-based selection is most consequential when parameter rank and held-out appearance disagree. L1 add shows a large gain, while L2 move and L3 delete consistently favor the cheaper ranking above the smallest cap. Training-mask error, center-only visibility, cached predictions, and interactions within and between groups can all affect this comparison. The greedy rule has no optimality or monotonic-quality guarantee.

The CL-Splats desk tests removal, where residual bottle geometry remains visible despite higher full-image PSNR. Our office acquisition tests insertion after silhouette-assisted reconstruction. We evaluated delivery on a separate recording and examined grouping after observing the insertion result. Both cases concern tabletop changes. Performance in other environments and metric surface accuracy remain open.

The fixed-endpoint comparisons separate the cost of ordering from the cost of fitting the scene. The image-based encoder costs more than Magnitude, and its largest changed-region gain occurs on L1 add. SplatStream's volume--opacity measure \cite{ref24} offers another inexpensive ordering rule. Its performance on these edit groups and byte caps has yet to be measured.

\section{Conclusion}

DeltaTwin-GS makes a local Gaussian update executable at multiple byte budgets against an identified base. At one quarter of the lossless update size, all seven benchmark prefixes exceeded the complete endpoint in full-image PSNR. The preferred ordering depended on the transition and the budget. Magnitude led on five of six synthetic transitions at both the 5\% and 10\% caps. The most consistent saving came from encoding a fixed set of edits at 8 bits, which removed 68.2--71.6\% of the bytes with less than 0.018 dB absolute full-image PSNR change. A deployment that requires bit-exact attributes can use XOR32 and retain the same prefix semantics.

\end{multicols}

\twocolumn

\section*{Acknowledgment}

The authors used OpenAI Codex to help implement and debug experimental software, run experiments, prepare the method diagram and plots, and edit the language of all sections. The authors designed the method and experiments and take responsibility for the manuscript, code, and results.

\input{references.tex}
\clearpage

\phantomsection\begin{IEEEbiography}[{\includegraphics[width=1in,height=1.25in,keepaspectratio]{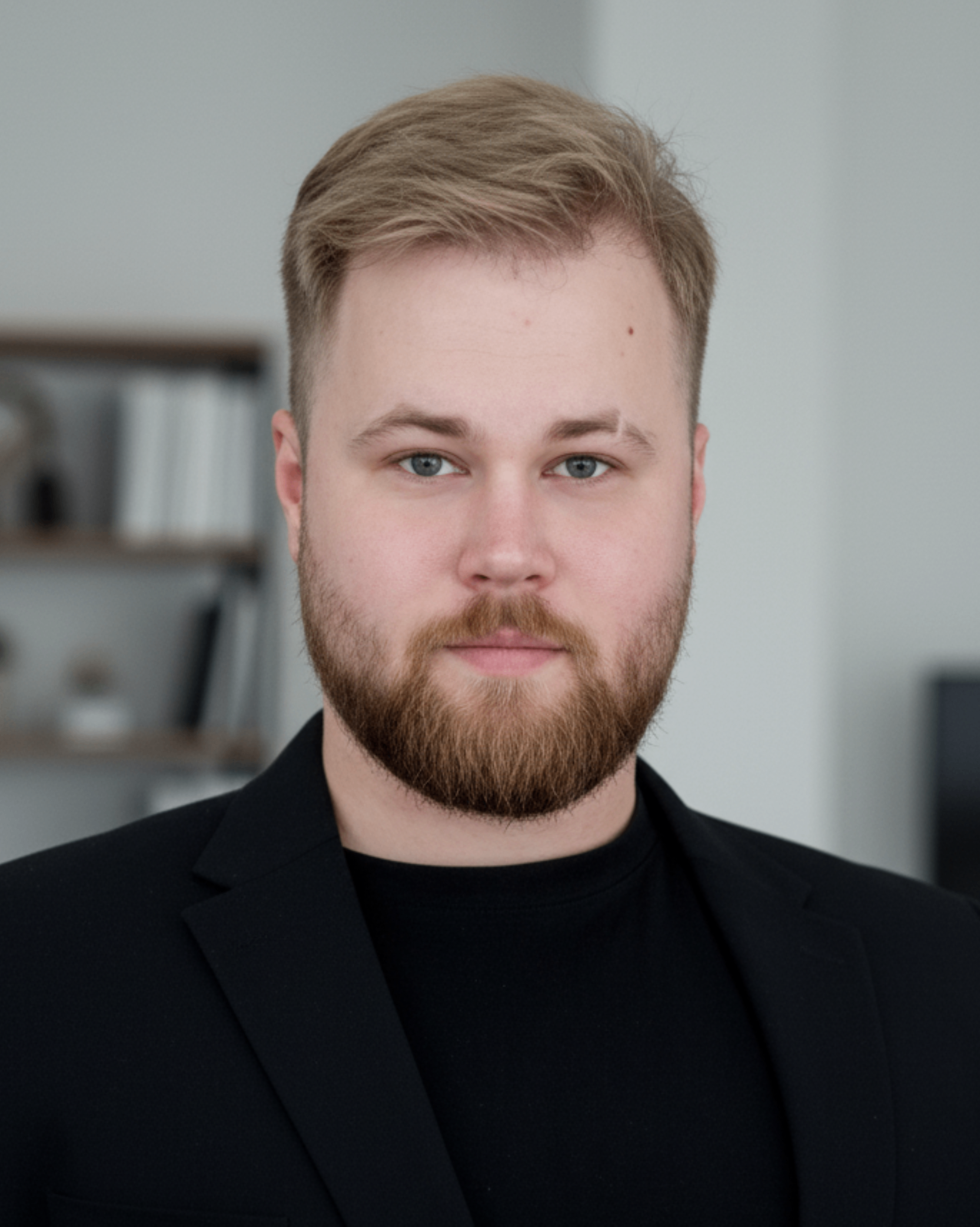}}]{Jaroslav Venjarski} was born in 1997. He received the M.S. degree in telecommunications from the Slovak University of Technology in Bratislava, Slovakia, in 2021, and the Ph.D. degree in telecommunications from the same university in 2026. He is a Research Assistant with the Institute of Multimedia Information and Communication Technologies at the Slovak University of Technology. His research interests lie at the intersection of classical image processing and 3D computer graphics. His primary focus is on foundational computer vision techniques, including robust feature matching and 3D scene reconstruction. His current work involves leveraging these methods for novel view synthesis, specifically addressing the challenge of generating virtual camera perspectives from a limited number of input views for applications in real-time immersive telepresence and communication systems.
\end{IEEEbiography}

\phantomsection\begin{IEEEbiography}[{\includegraphics[width=1in,height=1.25in,keepaspectratio]{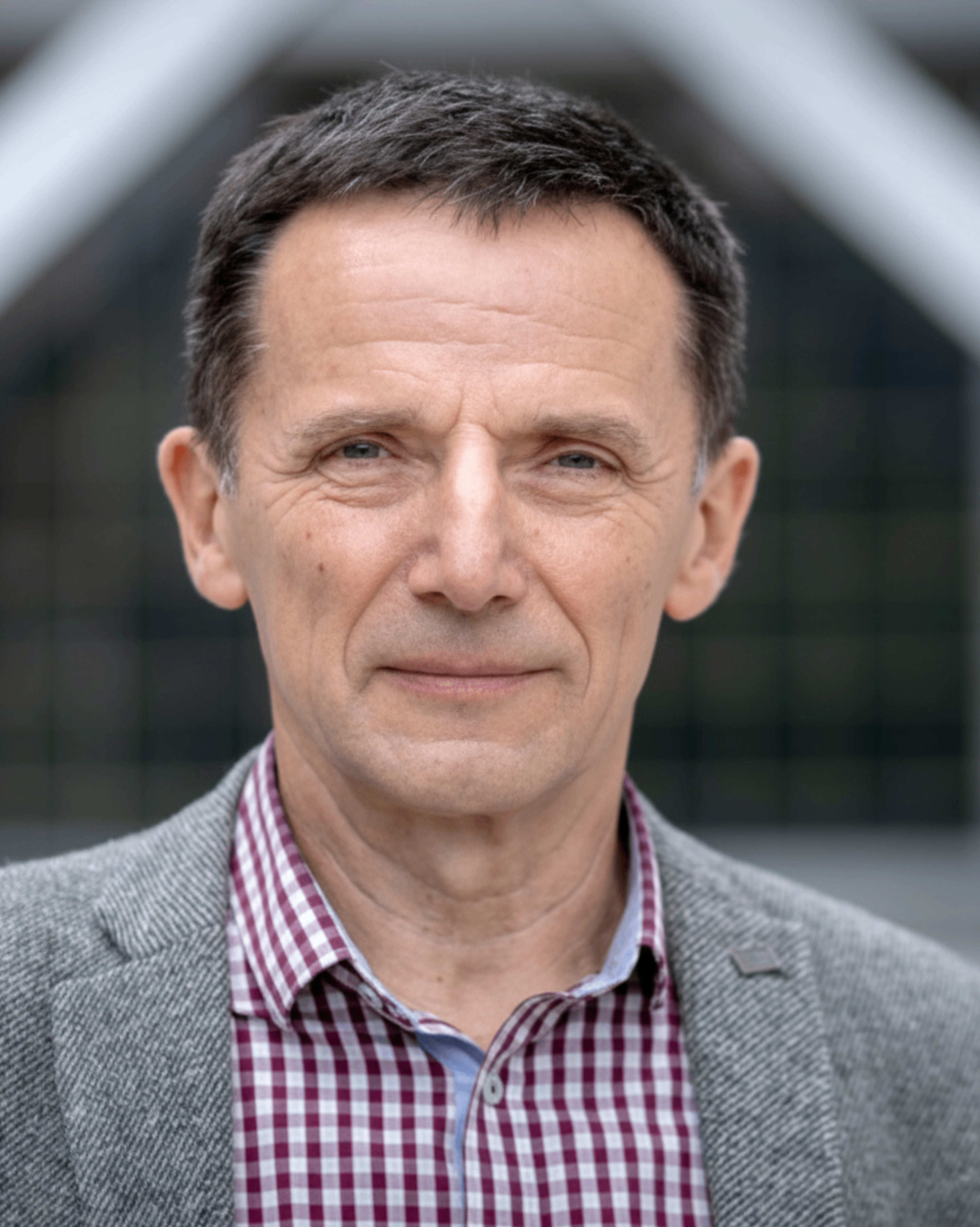}}]{Gregor Rozinaj} was born in 1957. He is a researcher in telecommunications and multimedia systems with a focus on artificial intelligence and machine learning. His work spans signal processing, computer vision, telepresence, and large language models, with applications in 3D imaging and multimedia. He has authored more than 400 publications, many indexed in Web of Science and Scopus. His international experience includes algorithm and systems development for Alcatel SEL and the University of Stuttgart in Germany. As founder of the Multimedia Communications Laboratory, he leads interdisciplinary research, participates in international collaborations, and serves on editorial boards.
\end{IEEEbiography}

\vfill\newpage

\phantomsection\begin{IEEEbiography}[{\includegraphics[width=1in,height=1.25in,keepaspectratio]{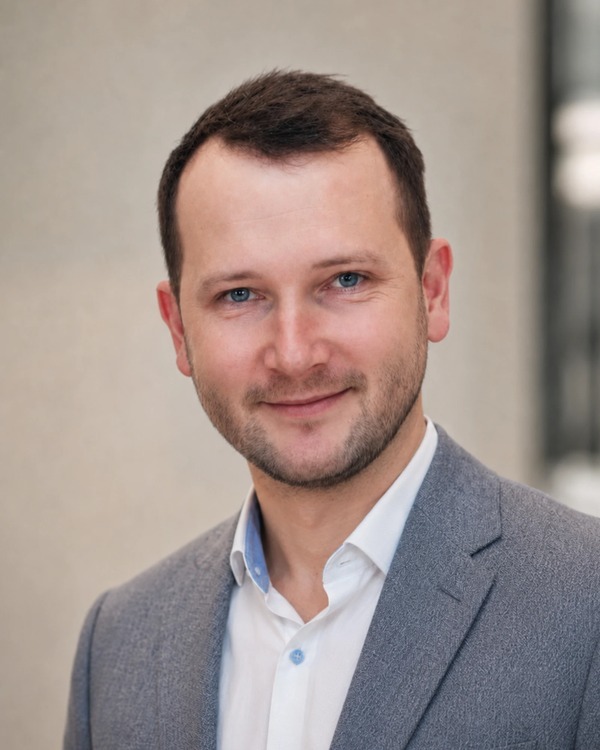}}]{Marek Van\v{c}o} received the M.S. and Ph.D. degrees in telecommunications from the Slovak University of Technology in Bratislava, Slovakia, in 2011 and 2017, respectively. He is a researcher with the Institute of Multimedia Information and Communication Technologies at the same university. His research focuses on machine learning, large language models, and AI systems for multimedia processing.
\end{IEEEbiography}

\phantomsection\begin{IEEEbiography}[{\includegraphics[width=1in,height=1.25in,keepaspectratio]{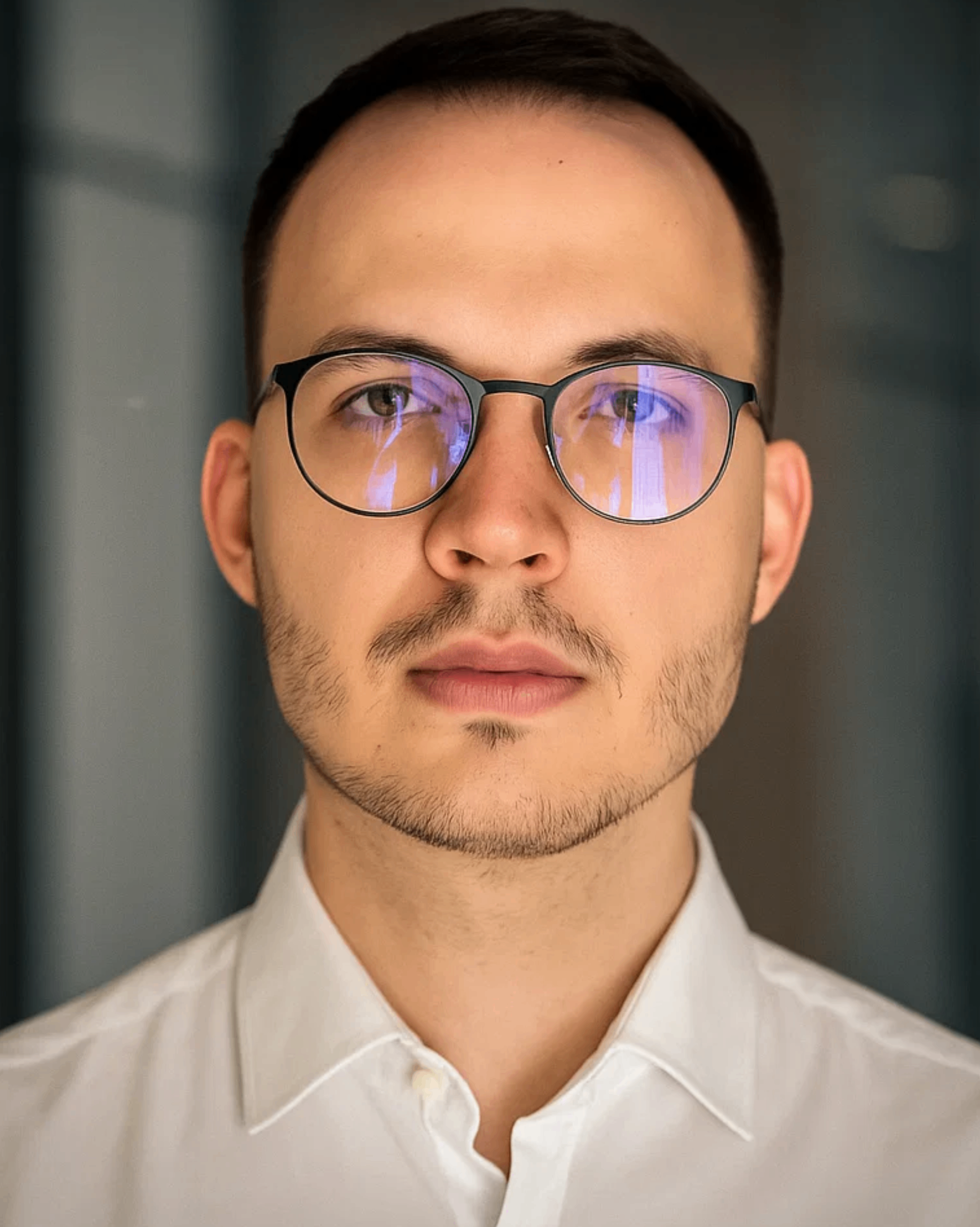}}]{\v{S}imon Tibensk\'{y}} was born in 1995. He received the M.S. degree in Telecommunications in 2021 from the Faculty of Electrical Engineering and Information Technology, Slovak University of Technology in Bratislava, and holds a Ph.D. from the same university. He is a Research Assistant with the Institute of Multimedia Information and Communication Technologies. His research interests lie at the intersection of 3D computer vision and photogrammetry, with a primary focus on methods such as Gaussian Splatting and 3D reconstruction. His current research focuses on advancing Gaussian Splatting techniques, including their extension to dynamic scenes and the development of general enhancements to improve reconstruction quality and efficiency. The goal of his work is to create more versatile and robust 3D scene representations for a wide range of real-time applications.
\end{IEEEbiography}

\EOD\vfill
\end{document}

%% file: tables/table1.tex
\begin{minipage}{\linewidth}
\tablecaption{Held-out quality of four deployment states. Magnitude and v2 have a common cap of 25\% of the complete XOR32 file. Bytes are actual transmitted lengths. Higher PSNR and SSIM and lower LPIPS indicate better fidelity. The desk has no independent regional mask.}
\label{tab:1}
\centering
\begingroup\fontsize{7.5}{8.8}\selectfont\setlength{\tabcolsep}{3pt}\renewcommand{\arraystretch}{1.05}
\begin{tabular*}{\linewidth}{@{\extracolsep{\fill}}llrrrrrrr@{}}
\toprule
\shortstack{Transition} & \shortstack{State} & \shortstack{Bytes} & \shortstack{Groups} & \shortstack{Changed\\PSNR (dB)} & \shortstack{Unchanged\\PSNR (dB)} & \shortstack{Full PSNR\\(dB)} & \shortstack{SSIM} & \shortstack{LPIPS} \\
\midrule
L1 add & No update & 0 & -- & 17.528 & 28.599 & 27.688 & 0.9799 & 0.0204 \\
L1 add & Complete local & 2,595,322 & -- & 21.635 & 27.463 & 27.236 & 0.9805 & 0.0197 \\
L1 add & Magnitude & 638,011 & 14 & 20.294 & 28.342 & 27.923 & 0.9818 & 0.0187 \\
L1 add & v2 & 644,004 & 15 & 22.221 & 28.329 & 28.083 & 0.9829 & 0.0183 \\
\addlinespace[1.2pt]
L1 delete & No update & 0 & -- & 12.861 & 28.764 & 26.646 & 0.9791 & 0.0236 \\
L1 delete & Complete local & 2,327,978 & -- & 13.568 & 27.317 & 25.946 & 0.9754 & 0.0246 \\
L1 delete & Magnitude & 581,721 & 13 & 13.790 & 27.711 & 26.283 & 0.9772 & 0.0240 \\
L1 delete & v2 & 552,526 & 16 & 13.792 & 28.579 & 26.879 & 0.9792 & 0.0226 \\
\addlinespace[1.2pt]
L1 move & No update & 0 & -- & 12.864 & 28.817 & 25.000 & 0.9725 & 0.0310 \\
L1 move & Complete local & 2,382,853 & -- & 15.819 & 28.386 & 26.300 & 0.9756 & 0.0283 \\
L1 move & Magnitude & 593,869 & 14 & 15.883 & 28.524 & 26.399 & 0.9762 & 0.0283 \\
L1 move & v2 & 586,215 & 16 & 15.827 & 28.752 & 26.513 & 0.9763 & 0.0280 \\
\addlinespace[1.2pt]
L1 multi & No update & 0 & -- & 9.836 & 29.099 & 22.705 & 0.9644 & 0.0433 \\
L1 multi & Complete local & 2,767,922 & -- & 11.927 & 28.405 & 24.005 & 0.9703 & 0.0364 \\
L1 multi & Magnitude & 681,191 & 13 & 11.381 & 29.049 & 23.825 & 0.9696 & 0.0375 \\
L1 multi & v2 & 662,819 & 16 & 11.739 & 29.020 & 24.075 & 0.9706 & 0.0363 \\
\addlinespace[1.2pt]
L2 move & No update & 0 & -- & 28.736 & 43.626 & 30.529 & 0.9619 & 0.0409 \\
L2 move & Complete local & 2,533,661 & -- & 26.528 & 41.956 & 28.319 & 0.9357 & 0.0628 \\
L2 move & Magnitude & 547,708 & 6 & 28.865 & 42.966 & 30.626 & 0.9615 & 0.0384 \\
L2 move & v2 & 608,133 & 12 & 28.827 & 42.951 & 30.592 & 0.9612 & 0.0390 \\
\addlinespace[1.2pt]
L3 delete & No update & 0 & -- & 25.078 & 32.995 & 32.855 & 0.9673 & 0.0401 \\
L3 delete & Complete local & 435,179 & -- & 26.005 & 30.540 & 30.521 & 0.9500 & 0.0636 \\
L3 delete & Magnitude & 102,110 & 7 & 26.351 & 32.928 & 32.843 & 0.9667 & 0.0407 \\
L3 delete & v2 & 103,227 & 9 & 25.893 & 32.951 & 32.842 & 0.9665 & 0.0410 \\
\addlinespace[1.2pt]
Desk & No update & 0 & -- & -- & -- & 18.437 & 0.8249 & 0.1672 \\
Desk & Complete local & 1,088,384 & -- & -- & -- & 19.365 & 0.7998 & 0.1864 \\
Desk & Magnitude & 257,043 & 7 & -- & -- & 18.996 & 0.8266 & 0.1624 \\
Desk & v2 & 261,166 & 11 & -- & -- & 19.514 & 0.8269 & 0.1615 \\
\bottomrule
\end{tabular*}\endgroup
\end{minipage}

%% file: tables/table2.tex
\begin{minipage}{\linewidth}
\tablecaption{Server time, client application time, and rendering throughput on an NVIDIA GeForce RTX 3060 (12 GB) with PyTorch 2.3.1 and gsplat on Windows. The two scoring columns use the same GPU implementation. Wall times include grouping, setup, and serialization with host inputs loaded. Rendering excludes metric computation.}
\label{tab:2}
\centering
\begingroup\fontsize{7.5}{8.8}\selectfont\setlength{\tabcolsep}{3pt}\renewcommand{\arraystretch}{1.05}
\begin{tabular*}{\linewidth}{@{\extracolsep{\fill}}lrrrrrrr@{}}
\toprule
\shortstack{Transition} & \shortstack{All-view\\score (s)} & \shortstack{Active-view\\score (s)} & \shortstack{Conditioning\\(s)} & \shortstack{v2 wall\\(s)} & \shortstack{Magnitude\\wall (s)} & \shortstack{Apply\\(ms)} & \shortstack{Render\\(fps)} \\
\midrule
L1 add & 19.38 & 3.03 & 4.53 & 9.24 & 0.38 & 83.5 & 144.4 \\
L1 delete & 21.52 & 3.36 & 5.24 & 9.20 & 0.39 & 75.2 & 132.6 \\
L1 move & 20.67 & 3.19 & 4.58 & 9.09 & 0.38 & 85.1 & 146.5 \\
L1 multi & 20.09 & 3.07 & 4.53 & 8.85 & 0.38 & 75.9 & 148.4 \\
L2 move & 14.79 & 2.46 & 3.68 & 7.11 & 0.36 & 63.9 & 215.1 \\
L3 delete & 7.24 & 1.22 & 1.93 & 3.38 & 0.10 & 22.3 & 401.0 \\
Desk & 16.04 & 4.47 & 6.95 & 12.66 & 0.87 & 214.1 & 125.8 \\
\bottomrule
\end{tabular*}\endgroup
\end{minipage}

%% file: tables/table3.tex
\begin{minipage}{\linewidth}
\tablecaption{Changed-region PSNR difference (v2 minus Magnitude, dB), computed from the held-out evaluations underlying Fig.~\ref{fig:2} and rounded to 0.01 dB. The caps are percentages of the complete XOR32 file. The last column counts paired test views in which v2 scored higher at 25\%, out of all views containing changed pixels.}
\label{tab:3}
\centering
\begingroup\fontsize{7.5}{8.8}\selectfont\setlength{\tabcolsep}{3pt}\renewcommand{\arraystretch}{1.05}
\begin{tabular*}{\linewidth}{@{\extracolsep{\fill}}lrrrrrrrr@{}}
\toprule
\shortstack{Transition} & \shortstack{1\%} & \shortstack{5\%} & \shortstack{10\%} & \shortstack{25\%} & \shortstack{50\%} & \shortstack{75\%} & \shortstack{100\%} & \shortstack{Views favoring v2 at 25\%} \\
\midrule
L1 add & 0.00 & +0.18 & +1.12 & +1.93 & +0.71 & +0.35 & +0.42 & 23/25 \\
L1 delete & 0.00 & \ensuremath{-}0.68 & \ensuremath{-}0.29 & 0.00 & +0.11 & +0.19 & +0.22 & 15/25 \\
L1 move & 0.00 & \ensuremath{-}1.28 & \ensuremath{-}0.74 & \ensuremath{-}0.06 & 0.00 & +0.03 & +0.04 & 5/25 \\
L1 multi & 0.00 & \ensuremath{-}0.02 & \ensuremath{-}0.06 & +0.36 & +0.24 & +0.04 & +0.05 & 22/25 \\
L2 move & 0.00 & \ensuremath{-}0.16 & \ensuremath{-}0.16 & \ensuremath{-}0.04 & \ensuremath{-}0.06 & \ensuremath{-}0.08 & \ensuremath{-}0.06 & 9/25 \\
L3 delete & 0.00 & \ensuremath{-}0.17 & \ensuremath{-}0.57 & \ensuremath{-}0.46 & \ensuremath{-}0.58 & \ensuremath{-}0.56 & \ensuremath{-}0.44 & 3/6 \\
\bottomrule
\end{tabular*}\endgroup
\end{minipage}

%% file: tables/table4.tex
\begin{minipage}{\linewidth}
\tablecaption{Operation counts in the complete endpoint and v2 prefix at 25\%. Births are optimizer-created rows. The three prefixes with births carry 421, 544, and 162 new Gaussians, respectively.}
\label{tab:4}
\centering
\begingroup\fontsize{7.5}{8.8}\selectfont\setlength{\tabcolsep}{3pt}\renewcommand{\arraystretch}{1.05}
\begin{tabular*}{\linewidth}{@{\extracolsep{\fill}}lrrrrrr@{}}
\toprule
\shortstack{Transition} & \shortstack{Complete\\updates} & \shortstack{Complete\\deletions} & \shortstack{Complete\\births} & \shortstack{Prefix\\updates} & \shortstack{Prefix\\deletions} & \shortstack{Prefix\\births} \\
\midrule
L1 add & 10583 & 1314 & 1936 & 2642 & 179 & 421 \\
L1 delete & 11316 & 2380 & 0 & 2626 & 798 & 0 \\
L1 move & 11517 & 1308 & 0 & 2777 & 428 & 0 \\
L1 multi & 11627 & 2627 & 1769 & 2594 & 867 & 544 \\
L2 move & 12188 & 15293 & 0 & 2961 & 2191 & 0 \\
L3 delete & 2170 & 2417 & 0 & 502 & 144 & 0 \\
Desk & 4097 & 5810 & 1113 & 1071 & 663 & 162 \\
\bottomrule
\end{tabular*}\endgroup
\end{minipage}

%% file: tables/table5.tex
\begin{minipage}{\linewidth}
\tablecaption{Rectangular-crop PSNR (dB) for every held-out view illustrated in Figs. 3 and 7(a). The same crop is used across methods within a row. Scores use the native 8-bit RGB samples embedded in the figures, before display scaling. Each entry describes one view.}
\label{tab:5}
\centering
\begingroup\fontsize{7.5}{8.8}\selectfont\setlength{\tabcolsep}{3pt}\renewcommand{\arraystretch}{1.05}
\begin{tabular*}{\linewidth}{@{\extracolsep{\fill}}lrrrrrr@{}}
\toprule
\shortstack{View} & \shortstack{Pixels} & \shortstack{No update} & \shortstack{Complete} & \shortstack{Magnitude} & \shortstack{v1 rule} & \shortstack{v2} \\
\midrule
L1 add / 0137 & 107 \ensuremath{\times} 87 & 21.95 & 20.89 & 22.01 & -- & 22.25 \\
Desk / day\_1\_0020 & 264 \ensuremath{\times} 175 & 15.72 & 16.81 & 16.16 & -- & 16.73 \\
Insertion / E0019 & 150 \ensuremath{\times} 144 & 19.86 & 20.68 & 20.63 & 20.36 & 20.30 \\
\bottomrule
\end{tabular*}\endgroup
\end{minipage}

%% file: tables/table6.tex
\begin{minipage}{\linewidth}
\tablecaption{Effect of enabling the unchanged-region penalty, \(\lambda_u\) = 2 minus \(\lambda_u\) = 0, in dB. C and U denote changed- and unchanged-region PSNR. Positive \ensuremath{\Delta}U denotes better preservation. The two columns for each selection rule use the same cap.}
\label{tab:6}
\centering
\begingroup\fontsize{7.5}{8.8}\selectfont\setlength{\tabcolsep}{3pt}\renewcommand{\arraystretch}{1.05}
\begin{tabular*}{\linewidth}{@{\extracolsep{\fill}}lrrrrr@{}}
\toprule
\shortstack{Transition} & \shortstack{Cap (\%)} & \shortstack{Singleton \ensuremath{\Delta}C} & \shortstack{Singleton \ensuremath{\Delta}U} & \shortstack{Conditioned \ensuremath{\Delta}C} & \shortstack{Conditioned \ensuremath{\Delta}U} \\
\midrule
L1 add & 25 & 0.000 & 0.000 & \ensuremath{-}0.036 & 0.034 \\
L1 add & 50 & 0.000 & 0.000 & 0.170 & 0.050 \\
L1 add & 75 & 0.096 & 0.106 & 0.055 & 0.092 \\
L1 add & 100 & 0.005 & 0.017 & 0.055 & 0.092 \\
L1 delete & 25 & 0.000 & 0.000 & 0.000 & \ensuremath{-}0.007 \\
L1 delete & 50 & 0.002 & 0.103 & 0.008 & 0.091 \\
L1 delete & 75 & 0.001 & 0.039 & 0.008 & 0.091 \\
L1 delete & 100 & \ensuremath{-}0.035 & 0.101 & 0.008 & 0.091 \\
L1 move & 25 & 0.000 & 0.000 & 0.000 & 0.000 \\
L1 move & 50 & 0.015 & 0.050 & 0.013 & 0.005 \\
L1 move & 75 & \ensuremath{-}0.003 & 0.009 & 0.012 & 0.030 \\
L1 move & 100 & \ensuremath{-}0.005 & \ensuremath{-}0.013 & 0.012 & 0.030 \\
L1 multi & 25 & 0.000 & 0.000 & 0.000 & 0.000 \\
L1 multi & 50 & 0.000 & 0.000 & 0.064 & \ensuremath{-}0.005 \\
L1 multi & 75 & 0.001 & 0.163 & 0.004 & 0.159 \\
L1 multi & 100 & 0.002 & 0.050 & 0.004 & 0.159 \\
L2 move & 25 & 0.000 & 0.000 & 0.000 & 0.000 \\
L2 move & 50 & 0.006 & \ensuremath{-}0.008 & \ensuremath{-}0.011 & 0.042 \\
L2 move & 75 & 0.006 & \ensuremath{-}0.015 & 0.043 & 0.028 \\
L2 move & 100 & 0.013 & 0.010 & 0.043 & 0.028 \\
L3 delete & 25 & \ensuremath{-}0.263 & 0.212 & \ensuremath{-}0.194 & 0.225 \\
L3 delete & 50 & \ensuremath{-}0.177 & 0.229 & \ensuremath{-}0.224 & 0.220 \\
L3 delete & 75 & \ensuremath{-}0.284 & 0.214 & 0.130 & 0.243 \\
L3 delete & 100 & 0.000 & 0.000 & 0.130 & 0.243 \\
\bottomrule
\end{tabular*}\endgroup
\end{minipage}

%% file: tables/table7.tex
\begin{minipage}{\linewidth}
\tablecaption{Precision ablation at the 25\% XOR32 selection. The ratio is XOR32 bytes divided by quantized bytes. Differences are quantized minus XOR32 on the same decoded operations. PSNR is in dB and a lower LPIPS is better.}
\label{tab:7}
\centering
\begingroup\fontsize{7.5}{8.8}\selectfont\setlength{\tabcolsep}{3pt}\renewcommand{\arraystretch}{1.05}
\begin{tabular*}{\linewidth}{@{\extracolsep{\fill}}lrrrrrr@{}}
\toprule
\shortstack{Transition} & \shortstack{Bits} & \shortstack{Bytes} & \shortstack{Byte ratio} & \shortstack{\ensuremath{\Delta} full PSNR} & \shortstack{\ensuremath{\Delta} changed PSNR} & \shortstack{\ensuremath{\Delta} LPIPS} \\
\midrule
L1 add & 16 & 369,487 & 1.74 & 0.0001 & 0.0001 & 0.00000 \\
L1 add & 8 & 183,079 & 3.52 & \ensuremath{-}0.0178 & \ensuremath{-}0.0201 & 0.00002 \\
L1 delete & 16 & 319,253 & 1.73 & 0.0000 & 0.0000 & 0.00000 \\
L1 delete & 8 & 157,650 & 3.50 & \ensuremath{-}0.0006 & \ensuremath{-}0.0022 & \ensuremath{-}0.00001 \\
L1 move & 16 & 337,119 & 1.74 & 0.0000 & 0.0000 & 0.00000 \\
L1 move & 8 & 167,879 & 3.49 & 0.0017 & \ensuremath{-}0.0017 & 0.00000 \\
L1 multi & 16 & 382,686 & 1.73 & 0.0000 & 0.0001 & 0.00000 \\
L1 multi & 8 & 194,781 & 3.40 & 0.0035 & \ensuremath{-}0.0015 & 0.00003 \\
L2 move & 16 & 351,077 & 1.73 & 0.0000 & 0.0000 & 0.00000 \\
L2 move & 8 & 174,004 & 3.49 & \ensuremath{-}0.0007 & \ensuremath{-}0.0004 & 0.00000 \\
L3 delete & 16 & 61,667 & 1.67 & 0.0000 & 0.0000 & 0.00000 \\
L3 delete & 8 & 32,867 & 3.14 & \ensuremath{-}0.0003 & \ensuremath{-}0.0036 & 0.00000 \\
Desk & 16 & 154,331 & 1.69 & 0.0000 & -- & 0.00000 \\
Desk & 8 & 80,071 & 3.26 & \ensuremath{-}0.0041 & -- & 0.00003 \\
\bottomrule
\end{tabular*}\endgroup
\end{minipage}

%% file: tables/table8.tex
\begin{minipage}{\linewidth}
\tablecaption{Group-count ablation at the 25\% cap. All other selection settings and the endpoint are fixed within a transition. Server work includes base rendering, active-view singleton scoring, and conditioning.}
\label{tab:8}
\centering
\begingroup\fontsize{7.5}{8.8}\selectfont\setlength{\tabcolsep}{3pt}\renewcommand{\arraystretch}{1.05}
\begin{tabular*}{\linewidth}{@{\extracolsep{\fill}}lrrrrrr@{}}
\toprule
\shortstack{Transition} & \shortstack{Groups} & \shortstack{Admitted} & \shortstack{Bytes} & \shortstack{Changed\\PSNR (dB)} & \shortstack{Unchanged\\PSNR (dB)} & \shortstack{Server\\(s)} \\
\midrule
L1 add & 32 & 7 & 613,087 & 21.760 & 28.393 & 6.01 \\
L1 add & 64 & 15 & 644,004 & 22.221 & 28.329 & 8.42 \\
L1 add & 128 & 30 & 635,483 & 22.460 & 28.409 & 14.94 \\
L1 multi & 32 & 9 & 687,360 & 11.626 & 28.946 & 5.59 \\
L1 multi & 64 & 16 & 662,819 & 11.739 & 29.020 & 8.58 \\
L1 multi & 128 & 31 & 688,518 & 11.696 & 29.054 & 14.85 \\
\bottomrule
\end{tabular*}\endgroup
\end{minipage}

%% file: tables/table9.tex
\begin{minipage}{\linewidth}
\tablecaption{Five fixed random permutations of the same spatial groups at the 25\% cap. Statistics describe changed-region PSNR (dB) across these orders. The permutations share an endpoint and test views.}
\label{tab:9}
\centering
\begingroup\fontsize{7.5}{8.8}\selectfont\setlength{\tabcolsep}{3pt}\renewcommand{\arraystretch}{1.05}
\begin{tabular*}{\linewidth}{@{\extracolsep{\fill}}lrrrr@{}}
\toprule
\shortstack{Transition} & \shortstack{v2} & \shortstack{Random mean} & \shortstack{Random SD} & \shortstack{Random range} \\
\midrule
L1 add & 22.221 & 19.395 & 0.877 & [18.321, 20.587] \\
L1 delete & 13.792 & 13.090 & 0.145 & [12.857, 13.224] \\
L1 move & 15.827 & 13.623 & 0.440 & [13.135, 14.156] \\
L1 multi & 11.739 & 10.520 & 0.290 & [10.125, 10.835] \\
L2 move & 28.827 & 28.472 & 0.252 & [28.111, 28.752] \\
L3 delete & 25.893 & 25.254 & 0.178 & [25.071, 25.540] \\
\bottomrule
\end{tabular*}\endgroup
\end{minipage}

%% file: tables/table10.tex
\begin{minipage}{\linewidth}
\tablecaption{Endpoint seed sensitivity at the 25\% cap. Quality entries are means and sample standard deviations across three endpoint seeds (20261020--20261022). Each paired difference compares v2 with Magnitude on the same endpoint and test views. Byte counts are mean v2 prefix lengths.}
\label{tab:10}
\centering
\begingroup\fontsize{7.5}{8.8}\selectfont\setlength{\tabcolsep}{3pt}\renewcommand{\arraystretch}{1.05}
\begin{tabular*}{\linewidth}{@{\extracolsep{\fill}}lrrrrr@{}}
\toprule
\shortstack{Transition} & \shortstack{Changed PSNR (dB)} & \shortstack{Unchanged PSNR (dB)} & \shortstack{Full PSNR (dB)} & \shortstack{Mean bytes} & \shortstack{Paired changed PSNR\\v2 minus Magnitude (dB)} \\
\midrule
L1 add & 22.116 \ensuremath{\pm} 0.203 & 28.323 \ensuremath{\pm} 0.021 & 28.072 \ensuremath{\pm} 0.035 & 614,285 & +1.943 \ensuremath{\pm} 0.025 \\
L1 multi & 11.663 \ensuremath{\pm} 0.091 & 29.050 \ensuremath{\pm} 0.060 & 24.031 \ensuremath{\pm} 0.046 & 679,837 & +0.234 \ensuremath{\pm} 0.128 \\
L2 move & 28.820 \ensuremath{\pm} 0.010 & 42.824 \ensuremath{\pm} 0.115 & 30.578 \ensuremath{\pm} 0.013 & 593,599 & \ensuremath{-}0.042 \ensuremath{\pm} 0.007 \\
\bottomrule
\end{tabular*}\endgroup
\end{minipage}

%% file: tables/table11.tex
\begin{minipage}{\linewidth}
\tablecaption{Upstream reconstruction on 64 changed-state training views. All states use the same target-defined crop. The recovered, silhouette-assisted endpoint is evaluated separately.}
\label{tab:11}
\centering
\begingroup\fontsize{7.5}{8.8}\selectfont\setlength{\tabcolsep}{3pt}\renewcommand{\arraystretch}{1.05}
\begin{tabular*}{\linewidth}{@{\extracolsep{\fill}}lrrrr@{}}
\toprule
\shortstack{Upstream state} & \shortstack{Full PSNR (dB)} & \shortstack{SSIM} & \shortstack{Crop PSNR (dB)} & \shortstack{New rows} \\
\midrule
Base & 25.127 & 0.9030 & 21.671 & -- \\
Original, no growth & 18.928 & 0.8172 & 23.955 & 0 \\
Cached, no growth & 18.892 & 0.8171 & 23.995 & 0 \\
Cached, with growth & 19.012 & 0.8202 & 23.845 & 2,492 \\
\bottomrule
\end{tabular*}\endgroup
\end{minipage}

%% file: tables/table12.tex
\begin{minipage}{\linewidth}
\tablecaption{Physical insertion on the same 31 evaluation cameras. All prefixes use XOR32 under a 166,558-byte cap. Each carries only births. PSNR is in dB. Regional values (\textsuperscript{\dag}) use exploratory target-derived annotations. Client time is the median of three checked applications.}
\label{tab:12}
\centering
\begingroup\fontsize{7.5}{8.8}\selectfont\setlength{\tabcolsep}{3pt}\renewcommand{\arraystretch}{1.05}
\begin{tabular*}{\linewidth}{@{\extracolsep{\fill}}lrrrrrrrrrrr@{}}
\toprule
\shortstack{State} & \shortstack{Bytes} & \shortstack{Groups} & \shortstack{Births} & \shortstack{Full} & \shortstack{SSIM} & \shortstack{LPIPS} & \shortstack{Changed\textsuperscript{\dag}} & \shortstack{Unchanged\textsuperscript{\dag}} & \shortstack{Core\textsuperscript{\dag}} & \shortstack{Encode\\(s)} & \shortstack{Client\\(ms)} \\
\midrule
No update & 0 & 0 & 0 & 24.810 & 0.89969 & 0.15626 & 15.448 & 24.9946 & 15.088 & -- & -- \\
Complete & 666,232 & 1 & 3,058 & 24.937 & 0.90116 & 0.14985 & 23.689 & 24.9923 & 25.699 & -- & -- \\
Magnitude & 162,043 & 15 & 717 & 24.925 & 0.90060 & 0.15089 & 21.525 & 24.9939 & 22.291 & 0.306 & 149.380 \\
v1 rule & 161,489 & 15 & 717 & 24.905 & 0.90030 & 0.15224 & 20.347 & 24.9940 & 20.708 & 51.284 & 151.121 \\
v2 & 161,025 & 15 & 718 & 24.904 & 0.90023 & 0.15190 & 19.995 & 24.9938 & 20.248 & 12.467 & 166.741 \\
\bottomrule
\end{tabular*}\endgroup
\end{minipage}